\RequirePackage{amsmath}   
\documentclass[final,5p,times,twocolumn]{elsarticle}

\usepackage[T1]{fontenc}
\AtBeginDocument{}
\usepackage[scaled=0.9]{helvet}
\usepackage{amssymb}
\usepackage{microtype}
\usepackage{graphicx}
\usepackage{xcolor}
\usepackage{booktabs,tabularx,multirow,array}
\usepackage{adjustbox}            
\usepackage{enumitem}
\usepackage[ruled,vlined,linesnumbered]{algorithm2e}
\usepackage[most]{tcolorbox}
\usepackage[hidelinks]{hyperref}
\usepackage{xurl}                 
\usepackage[capitalise]{cleveref}

\journal{Computer Networks}
\biboptions{sort&compress}

\newcommand{\cioc}{c_{\mathrm{ioc}}}          
\newcommand{\crep}{c_{\mathrm{rep}}}          
\newcommand{\rsoc}{r_{\mathrm{soc}}}          
\newcommand{\rcti}{r_{\mathrm{cti}}}          
\newcommand{\rir}{r_{\mathrm{ir}}}            
\newcommand{\rdir}{r_{\mathrm{dir}}}          
\newcommand{\pexp}{\phi_{\mathrm{exp}}}
\newcommand{\psoc}{\phi_{\mathrm{soc}}}
\newcommand{\pcti}{\phi_{\mathrm{cti}}}
\newcommand{\pir}{\phi_{\mathrm{ir}}}
\newcommand{\pdir}{\phi_{\mathrm{dir}}}
\newcommand{\KB}{\mathcal{D}}
\newcommand{\indep}{\mathrel{\perp\!\!\!\perp}}
\DeclareMathOperator*{\topk}{top\text{-}\mathit{k}}

\newcommand{\figone}{\ifdim\columnwidth>100mm 88mm\else\columnwidth\fi}   
\newcommand{\figtwo}{\ifdim\textwidth>184mm 183mm\else\textwidth\fi}      
\newcolumntype{Y}{>{\raggedright\arraybackslash\hspace{0pt}}X}
\newcolumntype{C}[1]{>{\centering\arraybackslash}p{#1}}
\newcolumntype{L}[1]{>{\raggedright\arraybackslash\hspace{0pt}}p{#1}}
\setlist{nosep,leftmargin=*}
\crefname{algocf}{Algorithm}{Algorithms}
\Crefname{algocf}{Algorithm}{Algorithms}
\crefname{algocfline}{line}{lines}
\Crefname{algocfline}{Line}{Lines}

\DontPrintSemicolon
\SetAlFnt{\small}
\SetAlCapFnt{\small}
\SetAlCapNameFnt{\small}

\SetCommentSty{algcomment}
\SetKwComment{Rem}{$\triangleright$\ }{}
\newcommand{\phase}[1]{\textsf{\footnotesize\bfseries #1}}
\SetKwInOut{KwIn}{Input}
\SetKwInOut{KwOut}{Output}
\let\oldnl\nl
\newcommand{\nonl}{\renewcommand{\nl}{\let\nl\oldnl}}   
\SetKwFunction{ExtractIOC}{ExtractIOC}
\SetKwFunction{ExtractText}{ExtractText}
\SetKwFunction{RecursiveSplit}{RecursiveSplit}

\definecolor{promptframe}{HTML}{5B6573}
\definecolor{promptback}{HTML}{F5F6F8}
\newtcolorbox{promptbox}[1]{enhanced, breakable, colback=promptback, colframe=promptframe,
  coltitle=white, fonttitle=\sffamily\footnotesize\bfseries, title={#1}, boxrule=0.5pt, arc=1.2mm,
  left=1.5mm, right=1.5mm, top=1.2mm, bottom=1.2mm, fontupper=\sffamily\footnotesize,
  before upper={\setlength{\parskip}{0.35em}\setlength{\parindent}{0pt}\raggedright}}
\newcommand{\slot}[1]{\texttt{\{#1\}}}

\begin{document}

\begin{frontmatter}

\title{ALERTA: Alert-to-Response LLM Engine for Role-Aligned Threat Analysis}

\author[1,2]{Amine Tellache\corref{cor1}}
\ead{aminetellache928@gmail.com}
\author[3]{Abdelaziz Amara Korba}
\ead{abdelaziz.amarakorba@gutech.edu.om}
\author[1]{Amdjed Mokhtari}
\ead{a.mokhtari@oodrive.com}
\author[1]{Horea Moldovan}
\ead{h.moldovan@oodrive.com}
\author[2]{Yacine Ghamri-Doudane}
\ead{yacine.ghamri@univ-lr.fr}
\cortext[cor1]{Corresponding author.}

\affiliation[1]{organization={Oodrive -- Trusted Cloud Solutions}, postcode={75010}, city={Paris}, country={France}}
\affiliation[2]{organization={L3i Laboratory, University of La Rochelle}, postcode={17000}, city={La Rochelle}, country={France}}
\affiliation[3]{organization={Computer Science Department, German University of Technology in Oman (GUtech)}, city={Muscat}, country={Oman}}

\begin{abstract}
The growing volume and complexity of security alerts make timely
incident response increasingly challenging. Security operations teams
must correlate alerts with heterogeneous cyber threat intelligence
to assess threats and determine how to respond.
Existing approaches based on large language models (LLMs) often
rely on a single source of intelligence and give limited attention
to how analysts and responders share evidence. Their ability to
ground recommendations in evidence from operational alerts remains
underexplored. We propose a retrieval-augmented framework
that combines indicator enrichment with semantic search over threat
reports. Three successive model calls produce a triage assessment,
a threat intelligence analysis, and a response plan for human review.
We evaluated the framework on 100 production alerts and ten
emulated incidents. Three LLM judges assigned mean groundedness
scores of 4.60/5 and 4.67/5, respectively. The combined context
received the highest mean relevance score in five of six comparisons
across judges and datasets. On production alerts, mean groundedness
was 4.60 for role-aligned generation and 4.11 for single-prompt
generation. A cybersecurity analyst preferred the role-aligned
response in all ten emulated cases. These findings suggest that
combining intelligence sources can improve context relevance and
that staged analysis can help ground recommendations in the
retrieved evidence.

\end{abstract}


\end{frontmatter}

\section{Introduction}\label{sec:intro}

The increasing complexity of networked infrastructures and the
continuous evolution of cyber threats have made incident response
(IR) a critical component of organizational cybersecurity.
Effective incident response requires the timely identification,
investigation, containment, and remediation of security incidents
to minimize their operational and financial
impact~\cite{mughal2022building}. However, the growing volume of
security alerts generated by modern monitoring infrastructures
places considerable pressure on Security Operations Centers
(SOCs). A 2023 survey found that SOC teams received an average
of 4{,}484 alerts per day and spent nearly three hours per day on manual
triage~\cite{noauthor_securitymagazine}. Under these conditions,
distinguishing potentially malicious activities from benign events
and determining appropriate response strategies remain significant
operational challenges.

Cyber Threat Intelligence (CTI) plays a central role in addressing
these challenges by providing contextual information about threat
actors, malicious indicators, attack campaigns, and adversarial
tactics, techniques, and procedures
(TTPs)~\cite{sun2023cyber}. Nevertheless, the effective integration
of CTI into incident response remains challenging due to the
heterogeneity, fragmentation, and continuous evolution of
intelligence sources~\cite{wagner2019cyber}. Indicator-level
intelligence provides information about the reputation and
observed activity of specific entities, whereas threat reports
provide broader insights into adversarial behavior and attack
strategies. Correlating these complementary sources with security
alerts requires substantial analytical effort and coordination
among SOC analysts, CTI analysts, and incident responders, each
with distinct responsibilities and information requirements.

Recent advances in large language models (LLMs) have created new
opportunities for automating the analysis and synthesis of
cybersecurity information. Existing studies have explored their
application to CTI summarization~\cite{peng2024ctisum}, attack
technique identification~\cite{alves2022leveraging}, and
knowledge graph construction~\cite{cheng2024ctinexus}.
Retrieval-augmented generation (RAG) further extends these
capabilities by incorporating external knowledge into the
generation process, enabling models to exploit domain-specific
and up-to-date information without repeated
fine-tuning~\cite{lewis2020retrieval,gao2023retrieval}.
More recently, LLM-based approaches have been investigated for
security alert analysis, incident investigation, and response
planning~\cite{lin2025ircopilot,patel2026agentra,roy2026agentsoc}.

Despite these advances, several challenges remain unresolved.
First, existing approaches often rely on a single source of
threat intelligence, limiting their ability to jointly exploit
indicator-level evidence and the broader behavioral context of
documented attacks. Second, although recent approaches employ
multi-stage reasoning and collaborative agents, the explicit
alignment of retrieved evidence and intermediate analyses with
the responsibilities of different incident response teams
remains insufficiently explored. Third, evaluations frequently
rely on curated datasets, confirmed attacks, or simulated
exercises, providing limited insight into the ability of these
systems to generate evidence-grounded recommendations from
unfiltered operational alerts. In particular, the respective
contributions of heterogeneous evidence retrieval and structured
reasoning to the quality of incident response recommendations
remain insufficiently understood.

To address these limitations, we propose a
retrieval-augmented framework for threat-informed incident
response that integrates heterogeneous threat intelligence with
role-aligned reasoning. The framework combines indicator-level
enrichment through CTI platforms with semantic retrieval over a
corpus of threat intelligence reports. It subsequently organizes
incident analysis into three successive stages corresponding to
the responsibilities of SOC analysts, CTI analysts, and incident
responders. Each stage receives evidence relevant to its
analytical responsibilities and produces an intermediate
assessment or response plan. This design explicitly structures
the flow of information across the incident response process
while preserving human oversight of response decisions.

Our previous work~\cite{tellache2025globecom} combined indicator enrichment
and report retrieval in a single response prompt. This study
extends that approach by separating triage, threat analysis, and
response planning into distinct model calls. We examine how
evidence passes between these stages and compare the resulting
responses with those generated by a single prompt. The main
contributions are summarized below.

\begin{itemize}

    \item
    We introduce a structured reasoning mechanism that aligns
    incident analysis with the complementary responsibilities of
    SOC analysts, CTI analysts, and incident responders. We
    formalize the dependencies between retrieved evidence,
    intermediate assessments, and response recommendations,
    explicitly characterizing the flow of information across
    successive reasoning stages.

    \item
    We investigate the complementarity of indicator-level
    enrichment and semantic retrieval over threat intelligence
    reports. We examine the extent to which combining these
    evidence sources improves contextual relevance compared
    with either source individually.

    \item
    We evaluate the framework on 100 randomly sampled alerts from a
    production security information and event management (SIEM)
    system and ten emulated incidents. Three LLM judges assess
    relevance and groundedness. We compare generation strategies
    on production alerts with retrieval held fixed and complement
    this analysis with expert review of the emulated incidents.

\end{itemize}

\Cref{sec:related} reviews prior work on threat intelligence and incident response.
\Cref{sec:framework} formulates the problem and describes how the framework retrieves
and uses evidence across the three analytical stages.
\Cref{sec:evaluation} presents the experimental methodology and results,
then discusses their operational implications and limitations.
\Cref{sec:conclusion} summarizes the findings and outlines directions for future research.

\section{Related work}\label{sec:related}
AI-driven methods are widely used in cybersecurity, notably for
intrusion detection~\cite{tellache2026collaborative,korba2026privacy,korba2026barop}
and forensic investigation~\cite{dunsin2024comprehensive,nisioti2023forensics}.
More recently, LLMs~\cite{zhang2025llmcyber,srinivas2025aisoc} have been
applied to threat prediction~\cite{diaf2024beyond,diaf2024bartpredict,diaf2026lightweight},
intrusion detection~\cite{korba2026tinycan} and binary
analysis~\cite{al2026llm}. Azad et al.~\cite{azad2021sharing} address privacy
in the exchange of alerts and incident data between organizations. We focus
on the decision between detection and containment, when an analyst must
interpret the alert in light of external intelligence.

\Cref{tab:related-work} compares the evidence available to each system, the intended users of its outputs and the data and criteria used for evaluation. We distinguish studies of confirmed attacks from studies that also consider potentially benign alerts.

\subsection{LLMs for cyber threat intelligence}

LLMs can extract and classify TTPs~\cite{noauthor_tram,alves2022leveraging,fayyazi2023uses}, summarize reports~\cite{peng2024ctisum,ji2024sevenllm} and generate detection rules from cloud intelligence~\cite{schwartz2024llmcloudhunter}. SOC workflows also combine indicator extraction, filtering and rule generation~\cite{tseng2024using,froudakis2025uncovering}. Knowledge graphs represent relationships between entities mentioned in reports~\cite{cheng2024ctinexus,zhang2024attackgplus,yang2026ctithinker,bouchiha2026tactickg}. Their coverage depends on which observations have already been documented. Benchmarks assess several aspects of CTI analysis~\cite{alam2024ctibench,cheng2025cticonnect}, but accurate extraction alone does not establish whether a particular recommendation is appropriate for a local incident.

\subsection{Retrieval augmentation for CTI}

Retrieval-augmented generation (RAG) supplies external evidence at inference time~\cite{lewis2020retrieval,gao2023retrieval}. Query construction and document segmentation influence which passages reach the generator~\cite{gao2023precise,latif2025chunking}. Some systems also plan successive retrieval steps~\cite{singh2025agenticrag}. Hamzic et al.~\cite{hamzic2026beyondrag} report gains of up to 35\% over vector retrieval on multi-hop questions by combining graph and text retrieval. Their four architectures use a common report corpus. We examine the additional information available from an indicator service.

A report may describe a familiar technique without mentioning the address in a new alert. Conversely, an indicator service may list the address without explaining the behavior that triggered the alert. This distinction motivates a comparison of the relevance of the two sources separately and together.

\subsection{LLM agents for alert triage and incident response}

Alert triage systems aim to reduce analyst workload~\cite{ndichu2026alertfatigue}. HuntGPT explains classifier outputs~\cite{ali2023huntgpt}. AIDR~\cite{zhao2025densereasoning} uses trained LoRA experts to retain decision-relevant reasoning steps and reports a 40.6\% reduction in latency relative to chain-of-thought prompting. Our task extends beyond triage to the preparation of containment and recovery recommendations~\cite{nist2025sp80061r3}.

Several studies decompose response tasks across agents. Liu~\cite{liu2024multiagentir,liu2025autobnbrag} compares team structures in the Backdoors~\&~Breaches tabletop game. Game outcomes measure how agents handle scripted scenarios but provide limited information about how closely their conclusions follow raw telemetry. Drammeh~\cite{drammeh2025orchestration} compares task decomposition with a single prompt. IRCopilot~\cite{lin2025ircopilot} coordinates four LLM sessions for post-intrusion investigation and reports subtask completion rates. Our study examines a related question at the point of alert review. We supply external CTI, retain separate outputs for each team and assess the support that the retrieved material provides for the response.

AgentSOC~\cite{roy2026agentsoc} explores how agents can adapt static response playbooks using LANL authentication data. Agentra~\cite{patel2026agentra} combines role-specific agents with ATT\&CK, D3FEND and NIST CSF~2.0. Its validation and action controls address the risks of executing a proposed plan. On 120 curated events, the authors report an increase in false-positive-aware F1 from 0.61 to 0.84 relative to a static playbook. That comparison leaves open how different sources of CTI affect the relevance of the retrieved evidence. Gao et al.~\cite{gao2026digitaltwin} explore another source of context by planning over a digital twin of the protected environment.

ExCyTIn-Bench~\cite{wu2025excytin} reports a best reward of 0.606 on multi-hop log investigation. OpenSec~\cite{barnes2026opensec} reports that one model achieved a containment rate of 100\% alongside a false-positive rate of 82.5\%. These results illustrate why the evaluation of a proposed plan should distinguish appropriate intervention from unnecessary containment.

\subsection{Structured reasoning, trust and evaluation}

Chain-of-thought prompting~\cite{reynolds2021prompt,kojima2022large,wei2022chain} and related approaches~\cite{yao2023tree,besta2024graph,yao2023react} decompose complex tasks into intermediate steps. Security applications include vulnerability analysis~\cite{nong2024chain} and IoT advice~\cite{zeng2025large}. Our unit of analysis is the document passed between roles. Each document is an explicit model output that an analyst can inspect, independent of any internal reasoning performed by the model~\cite{deepseek2025r1}. This distinction matters when different teams share responsibility for incident response~\cite{nist2025sp80061r3}.

Retrieved CTI can introduce misleading or malicious content into the model input~\cite{ferrag2025protocolexploits,shahriar2025agenticsecurity,xu2026securityduality,meng2025ctivuln}. A separate concern is how to evaluate the resulting documents. LLM judges~\cite{es2024ragas,zheng2023judge} can favor particular answer positions, longer responses or outputs from related models~\cite{gu2024llmjudgesurvey}. We therefore compare ratings from several models with an analyst's assessment.

\subsection{Research gaps and positioning}
\label{sec:gaps}

The reviewed literature highlights three main research gaps:
the limited integration of heterogeneous threat intelligence
sources, the insufficient alignment of automated reasoning
with the responsibilities of incident response teams, and the
limited evaluation of existing approaches on unfiltered
operational alerts, which may include benign
activity~\cite{barnes2026opensec}. To address these gaps,
our framework combines indicator-level enrichment with semantic
retrieval over threat intelligence reports, structures incident
analysis through role-aligned reasoning stages, and preserves
intermediate assessments to support traceability. We evaluate
the framework on both production alerts and emulated incidents,
combining automated evaluation with expert assessment to
examine the relevance and groundedness of the generated
responses. \Cref{tab:related-work} compares our framework with existing approaches.

\begin{table*}[t]
\centering
\caption{Comparison of systems for CTI and incident response. FP indicates whether the evaluation includes benign examples. N/A denotes unavailable labels for production alerts. KG denotes knowledge graph, IOC indicator of compromise and TI threat intelligence.}
\label{tab:related-work}
\footnotesize
\setlength{\tabcolsep}{4pt}
\renewcommand{\arraystretch}{1.14}
\begin{tabularx}{\textwidth}{@{}L{2.25cm}YYYL{1.75cm}YC{0.75cm}@{}}
\toprule
& \multicolumn{4}{c}{\textbf{System design}} & \multicolumn{2}{c}{\textbf{Evaluation}} \\
\cmidrule(lr){2-5}\cmidrule(l){6-7}
\textbf{Work} & \textbf{Task} & \textbf{Evidence} & \textbf{Reasoning} & \textbf{Output or user} & \textbf{Validation} & \textbf{FP} \\
\midrule
CTI extraction \& summarization~\cite{noauthor_tram,alves2022leveraging,peng2024ctisum,ji2024sevenllm,tseng2024using,schwartz2024llmcloudhunter}
& TTP/IOC extraction, summarization, rule synthesis
& Parametric or fine-tuned models; optional CTI feeds
& Classification or single-pass generation
& CTI analyst
& Curated CTI corpora; reference-based or qualitative
& No \\[2pt]
CTI knowledge graphs~\cite{cheng2024ctinexus,zhang2024attackgplus,yang2026ctithinker,bouchiha2026tactickg}
& KG construction and graph reasoning
& Offline report corpora
& Extraction + graph inference
& Analysts, tools
& Annotated reports; extraction F1
& No \\[2pt]
Alert triage~\cite{ali2023huntgpt,zhao2025densereasoning}
& Alert verdict and explanation
& Classifier features; domain-adapted LLMs
& Prompted or compressed CoT
& SOC, SOAR
& IDS and alert datasets; accuracy, latency
& Partial \\[2pt]
AutoBnB~\cite{liu2024multiagentir,liu2025autobnbrag}
& Tabletop IR decision making
& Document RAG over game scenarios
& Multi-agent collaboration
& Consolidated output
& Backdoors \& Breaches; game outcome
& No \\[2pt]
IRCopilot~\cite{lin2025ircopilot}
& Post-intrusion response
& Parametric knowledge
& Collaborative LLM sessions
& Consolidated output
& IR benchmarks and confirmed attacks
& No \\[2pt]
AgentSOC~\cite{roy2026agentsoc}
& SOC automation and response planning
& Enriched alert context
& Layered perception and planning agents
& Consolidated output
& Conceptual; limited LANL proof of concept
& No \\[2pt]
Agentra~\cite{patel2026agentra}
& Enterprise intrusion response
& ATT\&CK, D3FEND, CSF~2.0; TI gateway
& Role agents + planner--validator loop
& Plan + audit log
& 120 multi-source events; FP-aware F1
& Partial \\[2pt]
Benchmarks~\cite{wu2025excytin,barnes2026opensec}
& Investigation and calibration
& Logs; adversarial evidence
& Agentic loops
& Benchmark
& Azure and RL environments; controlled episodes
& Partial \\[2pt]
Domain CoT~\cite{nong2024chain,zeng2025large}
& Vulnerability mitigation and IoT advice
& Parametric knowledge
& Artifact-guided CoT
& Developer, user
& Code and IoT datasets
& No \\
\midrule
\textbf{This work}
& Incident response planning
& \textbf{VirusTotal + report retrieval}
& \textbf{Role-aligned SOC, CTI and IR stages}
& \textbf{Team-specific outputs}
& \textbf{100 production SIEM alerts + 10 emulated incidents; LLM ratings + expert review of emulated cases}
& \textbf{N/A} \\
\bottomrule
\end{tabularx}
\end{table*}

\section{Proposed framework}\label{sec:framework}

The framework addresses two questions. What evidence is available
for a given alert, and which parts of that evidence should inform each
analyst's assessment? We first define the task and its constraints, then
describe how the system retrieves evidence and passes the resulting
assessments between roles.

\subsection{Problem formulation and design goals}
\label{sec:problem}

We consider one SIEM alert $x$ at a time. An alert may include
a detection rule, timestamps, host or account identifiers, IP
addresses, domain names, URLs, and file hashes. Because an alert
can reflect benign or malicious activity, we use external
intelligence to help interpret these observations.

We draw on two complementary sources of intelligence. A set
$\mathcal{A}$ of CTI platforms provides indicator-level
information, including reputation, detection, and sighting data.
A corpus $\mathcal{C}$ of threat intelligence reports
describes threat actors, attack campaigns, and associated TTPs.
Both sources may provide incomplete information due to the
fragmentation of threat intelligence across public and restricted
repositories~\cite{wagner2019cyber}. We denote by $\bot$ the
absence of a matching indicator record.

Given a SIEM alert $x$, the intelligence sources $\mathcal{A}$
and $\mathcal{C}$, and a pretrained LLM $f_\theta$ with fixed
parameters, the objective is to generate three complementary
role-specific outputs:
\begin{equation}\label{eq:task}
R(x) = \bigl(\rsoc,\ \rcti,\ \rir\bigr),
\end{equation}
where $\rsoc$ denotes the initial alert assessment, $\rcti$
the contextual threat intelligence analysis, and $\rir$ the
incident response plan. Each output should be relevant to the
observed alert and grounded in the available evidence.
\Cref{tab:notation} summarizes the notation used throughout
the paper.

The proposed framework is designed to meet five complementary
objectives: \textbf{(G1) Evidence coverage}, by integrating
indicator-level intelligence and historical threat reports;
\textbf{(G2) Role alignment}, by tailoring the generated outputs
to the responsibilities and information requirements of each
analytical role; \textbf{(G3) Traceability}, by enabling the
verification of response recommendations against intermediate
assessments and retrieved evidence; \textbf{(G4) Adaptability},
by incorporating newly available threat intelligence without
retraining the underlying language model; and
\textbf{(G5) Human oversight}, by preserving human authority
over response decisions and the execution of recommended
actions.

\begin{table}[t]
\centering
\caption{Notation.}
\label{tab:notation}
\footnotesize
\renewcommand{\arraystretch}{1.12}
\begin{tabularx}{\columnwidth}{@{}l@{\hspace{2.2mm}}Y@{}}
\toprule
\textbf{Symbol} & \textbf{Meaning} \\
\midrule
$x$ & SIEM alert \\
$\mathcal{I}(x)$ & Typed indicators of compromise extracted from $x$ \\
$\mathcal{A}$ & CTI platforms; $a(\iota)$ is the record of $a\in\mathcal{A}$ for indicator $\iota$, or $\bot$ \\
$\mathcal{C}$ & Corpus of narrative CTI reports \\
$\chi_L$ & Recursive text splitter with target chunk size $L$ \\
$E$ & Text encoder, $E(\cdot)\in\mathbb{R}^{p}$ \\
$\KB$ & Vector index of report chunks \\
$f_\theta$ & Pre-trained LLM used as generator \\
$\pexp$ & Query-expansion prompt template \\
$\phi_\rho$ & Prompt template of role $\rho\in\{\mathrm{soc},\mathrm{cti},\mathrm{ir}\}$ \\
$\tilde{x}$, $\mathbf{q}$ & Expanded alert and its embedding \\
$s(\mathbf{q},d)$ & Cosine similarity between query and chunk $d$ \\
$k$ & Retrieval depth \\
$\cioc$ & Indicator-level context (Phase~1) \\
$\crep$ & Report-level context (Phase~2) \\
$\rsoc,\rcti,\rir$ & Role-specific outputs (Phase~3) \\
$\rdir$ & Output of direct single-prompt generation \\
$\mathcal{J}$ & Set of LLM judges \\
\bottomrule
\end{tabularx}
\end{table}

\subsection{System architecture}\label{sec:architecture}

\begin{figure*}[t]
\centering
\includegraphics[width=\figtwo]{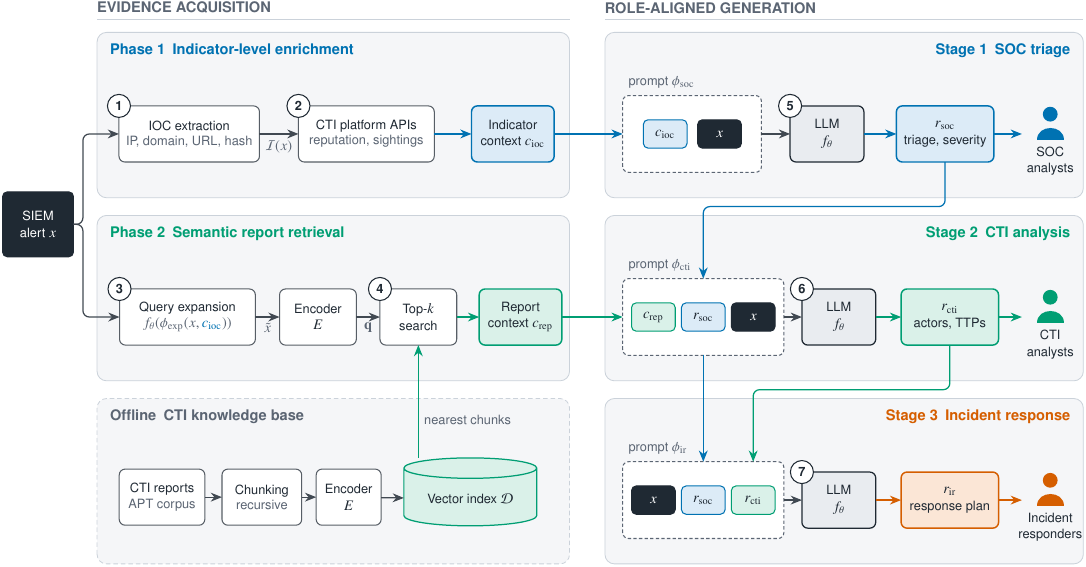}
\caption{Inputs to each stage of the proposed framework. The SOC stage receives indicator records $\cioc$. The CTI stage receives the SOC assessment and report passages $\crep$. The IR stage receives both assessments. All three stages also receive the original alert $x$.}
\label{fig:architecture}
\end{figure*}

Building on our previous work~\cite{tellache2025globecom}, the proposed
framework integrates dual-channel threat intelligence retrieval
with role-aligned reasoning to support incident response.
As illustrated in \cref{fig:architecture}, the architecture
comprises two main components: offline indexing and online
incident analysis. The offline component constructs a searchable
knowledge base from threat intelligence reports. During online
analysis, the system first extracts and enriches the indicators
associated with the incoming alert (steps~1--2). The resulting
intelligence supports the initial SOC assessment and guides
query expansion and semantic report retrieval (steps~3--4).
The retrieved evidence is subsequently processed through three
role-aligned reasoning stages (steps~5--7), producing an initial
alert assessment, a contextual threat intelligence analysis,
and an incident response plan.

\subsection{Evidence retrieval}\label{sec:retrieval}

The system indexes threat reports offline. At query time, it uses the
indicator records retrieved for an alert to guide the search for relevant
passages in that index.

\subsubsection{Offline construction of the CTI knowledge base}

The knowledge base is built from publicly available collections of reports on Advanced Persistent Threat (APT) and cybercriminal campaigns~\cite{noauthor_vx_nodate}. Unlike indicator feeds, such reports go beyond raw observables: they profile threat actors and their motivations, describe attack methodologies and TTPs, outline entire kill-chain stages and provide defensive guidance. Each report $D\in\mathcal{C}$ is converted from PDF to text, cleaned and segmented by a recursive character splitter $\chi_L$~\cite{latif2025chunking}, which splits hierarchically from coarse units (paragraphs) to finer ones (sentences, then words) until the target chunk size $L$ is reached. This preserves the local semantic structure of a report while keeping chunks short enough to be indexed and retrieved efficiently. Every chunk is embedded by the encoder $E$ and stored with the identifier and source of its report:
\begin{equation}\label{eq:index}
\KB \;=\; \bigcup_{D\in\mathcal{C}} \bigl\{\, \bigl(d,\ E(d),\ \mathrm{meta}(D)\bigr) \;:\; d\in\chi_L(D) \,\bigr\}.
\end{equation}
\Cref{alg:offline} summarizes the procedure. The index is the only component that changes when new intelligence arrives: adding a report amounts to appending its chunks to $\KB$ (G4). The monetary and computational benefits of avoiding repeated fine-tuning are not quantified in this study.

\begin{algorithm}[t]
\caption{Offline construction of the CTI knowledge base}\label{alg:offline}
\KwIn{report corpus $\mathcal{C}$; encoder $E$; chunk size $L$}
\KwOut{vector index $\KB$}
$\KB\gets\emptyset$\;
\ForEach{report $D\in\mathcal{C}$}{
  $t\gets$ \ExtractText{$D$} \Rem*[r]{PDF to clean text}
  \ForEach{chunk $d\in$ \RecursiveSplit{$t,L$}}{
    $\KB\gets\KB\cup\{(d,\,E(d),\,\mathrm{meta}(D))\}$\;
  }
}
\Return{$\KB$}\;
\end{algorithm}

\subsubsection{Phase 1: indicator-level enrichment}\label{sec:phase1}

Phase~1 automates the lookups that SOC analysts routinely perform on the observables of an alert. An IOC parser extracts the set of typed indicators
\begin{equation}\label{eq:ioc}
\mathcal{I}(x) = \bigl\{(\iota_1,\tau_1),\dots,(\iota_m,\tau_m)\bigr\},
\end{equation}
where the type $\tau_i$ of indicator $\iota_i$ is an IP address, a domain name, a URL or a file hash, and each indicator is submitted to the platforms that support its type. A platform returns contextual metadata such as reputation scores, vendor detections, and associations with known campaigns. Lookups that return no record are discarded rather than propagated as empty context, and the remaining results form the indicator context
\begin{equation}\label{eq:cioc}
\cioc = \bigl\{\, (\iota,\,a,\,a(\iota)) \;:\; (\iota,\tau)\in\mathcal{I}(x),\ a\in\mathcal{A}_\tau,\ a(\iota)\neq\bot \,\bigr\}.
\end{equation}
Here $\mathcal{A}_\tau$ denotes the platforms that support type $\tau$. If no lookup returns a record, $\cioc$ is empty. An empty result provides no evidence that an observable is benign. Our implementation uses VirusTotal as the sole indicator service.

\subsubsection{Phase 2: query expansion and semantic report retrieval}\label{sec:phase2}

Short alerts often omit the behavioral descriptions used in reports. Following the intuition behind Hypothetical Document Embeddings (HyDE)~\cite{gao2023precise}, we use the alert and the available indicator records to generate an expanded query
\begin{equation}\label{eq:expand}
\tilde{x} = f_\theta\bigl(\pexp(x,\cioc)\bigr),
\end{equation}
a structured description comprising an incident overview, detailed IOCs, behavioral observations and relevant metadata. The expanded alert is embedded as $\mathbf{q}=E(\tilde{x})$ and compared with every indexed chunk by cosine similarity,
\begin{equation}\label{eq:cosine}
s(\mathbf{q},d) = \frac{\mathbf{q}^{\top}E(d)}{\lVert\mathbf{q}\rVert_2\,\lVert E(d)\rVert_2},
\end{equation}
and the $k$ highest-scoring passages form the report context. For an index entry $u=(d,E(d),\mathrm{meta}(D))$, let $d_u$ denote its passage. We write
\begin{equation}\label{eq:topk}
\crep = \topk_{u\in\KB}\; s(\mathbf{q},d_u),
\end{equation}
where $\topk$ returns the selected passages and their source metadata. For $\ell_2$-normalized vectors, $\lVert\mathbf{q}-E(d)\rVert_2^2 = 2-2\,s(\mathbf{q},d)$. Under this condition, cosine similarity and Euclidean distance induce the same ranking.

The expanded query guides retrieval. A detail introduced during expansion may influence which passages are selected, but it does not constitute independent evidence. We did not compare the expanded query with the original alert in isolation.

\subsection{Phase 3: role-aligned reasoning}\label{sec:phase3}

Inspired by the decomposition of tasks into intermediate steps~\cite{wei2022chain}, we use three separate calls to the same model. Each prompt $\phi_\rho$ specifies a role, a task and the inputs available for that task. We refer to this sequence as the role-aligned chain.
\begin{align}
\rsoc &= f_\theta\bigl(\psoc(x,\ \cioc)\bigr), \label{eq:soc}\\
\rcti &= f_\theta\bigl(\pcti(x,\ \rsoc,\ \crep)\bigr), \label{eq:cti}\\
\rir  &= f_\theta\bigl(\pir(x,\ \rsoc,\ \rcti)\bigr). \label{eq:ir}
\end{align}
The prompts in \ref{app:prompts} assign the following tasks.
\begin{itemize}
\item \emph{SOC stage} (\cref{eq:soc}). The model correlates the alert with the indicator context and produces an initial assessment: verification of the alert against known IOCs, a preliminary characterization of the threat, and a severity rating.
\item \emph{CTI stage} (\cref{eq:cti}). The model enriches the SOC findings with the report context and identifies threat-actor associations, campaign relationships and TTP mappings, citing the matched documents.
\item \emph{IR stage} (\cref{eq:ir}). The model synthesizes the two analyses into a response strategy that covers containment, eradication, recovery and prevention.
\end{itemize}

\begin{figure}[t]
\centering
\includegraphics[width=\figone]{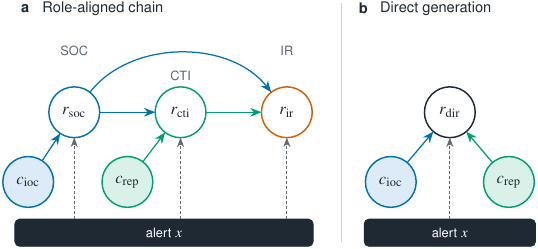}
\caption{Generation dependencies. (a)~In staged generation, retrieved material reaches the response plan through the SOC and CTI assessments. (b)~In direct generation, a single prompt includes both contexts. Shading indicates retrieved inputs and dashed arrows indicate the original alert.}
\label{fig:routing}
\end{figure}

\paragraph{Evidence routing} The SOC and CTI prompts receive different retrieved inputs. The IR prompt receives the original alert and both generated assessments. Assuming separate calls with no shared state beyond the specified inputs, the joint distribution of the outputs factorizes as
\begin{multline}\label{eq:factor}
p_\theta\bigl(\rsoc,\rcti,\rir \mid x,\cioc,\crep\bigr) = p_\theta\bigl(\rsoc \mid x,\cioc\bigr)\\
\times\; p_\theta\bigl(\rcti \mid x,\rsoc,\crep\bigr)\; p_\theta\bigl(\rir \mid x,\rsoc,\rcti\bigr),
\end{multline}
whereas the general chain rule would condition every factor on both contexts. Role alignment thus imposes three conditional-independence constraints,
\begin{equation}\label{eq:ci}
\begin{aligned}
\rsoc &\indep \crep \mid (x,\cioc),\\
\rcti &\indep \cioc \mid (x,\rsoc,\crep),\\
\rir  &\indep (\cioc,\crep) \mid (x,\rsoc,\rcti),
\end{aligned}
\end{equation}
which \cref{fig:routing}a depicts as a dependency graph. The baseline used in our ablation, direct generation, removes the intermediate artifacts and conditions a single response on all the evidence (\cref{fig:routing}b):
\begin{equation}\label{eq:direct}
\rdir = f_\theta\bigl(\pdir(x,\ \cioc,\ \crep)\bigr).
\end{equation}

\paragraph{Traceability and information loss} The third constraint in \cref{eq:ci} specifies which inputs the model can access when drafting the plan. Reviewers can compare the plan with the two assessments, but the constraint alone cannot guarantee that every recommendation has a supporting source. The same restriction limits the information available to the responder. Conditional on $x$, the Markov chain $(\cioc,\crep)\rightarrow(\rsoc,\rcti)\rightarrow\rir$ implies the data-processing inequality
\begin{equation}\label{eq:dpi}
I\bigl(\rir;\ \cioc,\crep \mid x\bigr) \;\le\; I\bigl(\rsoc,\rcti;\ \cioc,\crep \mid x\bigr),
\end{equation}
where $I$ denotes conditional mutual information given the alert. Once the assessments omit a detail, the final call cannot recover it directly from the retrieved records. An upstream error may therefore persist in the plan. The inequality does not predict response quality. We assess that question empirically in \cref{sec:results}.

\begin{figure*}[!t]
\centering
\includegraphics[width=\figtwo]{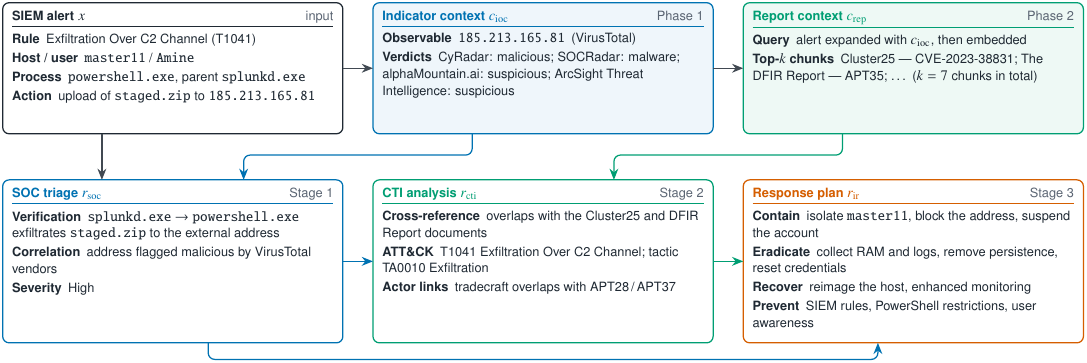}
\caption{Worked example on an emulated exfiltration alert (condensed outputs). The top row shows the alert and the two retrieved contexts. The bottom row shows the three role-specific outputs. Blue identifies indicator records and SOC findings, green identifies report passages and CTI findings, and orange identifies the response plan.}
\label{fig:example}
\end{figure*}

\subsection{End-to-end processing and computational cost}\label{sec:algorithm}

\Cref{alg:online} gives the complete online procedure. Phase~1 extracts the indicators (line~\ref{ln:ioc}) and aggregates the nonempty lookup results into $\cioc$ (lines~\ref{ln:loop}--\ref{ln:agg}). Phase~2 expands the alert (line~\ref{ln:exp}), embeds it (line~\ref{ln:emb}) and retrieves the $k$ nearest chunks (line~\ref{ln:topk}). Phase~3 runs the three stages of \cref{eq:soc,eq:cti,eq:ir} (lines~\ref{ln:soc}--\ref{ln:ir}) and returns one output per team (line~\ref{ln:ret}).

\begin{algorithm}[t]
\caption{Online processing of a SIEM alert to generate role-specific outputs}\label{alg:online}
\KwIn{alert $x$; LLM $f_\theta$; encoder $E$; CTI platforms $\mathcal{A}$; vector index $\KB$; retrieval depth $k$; templates $\pexp,\psoc,\pcti,\pir$}
\KwOut{outputs $(\rsoc,\rcti,\rir)$ for the SOC, CTI and IR teams}
\BlankLine
\nonl\phase{Phase 1 -- indicator-level enrichment}\;
$\mathcal{I}\gets$ \ExtractIOC{$x$} \Rem*[r]{typed observables}\nllabel{ln:ioc}
$\cioc\gets\emptyset$\;
\ForEach{$(\iota,\tau)\in\mathcal{I}$\nllabel{ln:loop}}{
  \ForEach{$a\in\mathcal{A}$ supporting type $\tau$}{
    $s\gets a(\iota)$ \Rem*[r]{reputation, sightings}
    \lIf{$s\neq\bot$}{$\cioc\gets\cioc\cup\{(\iota,a,s)\}$\nllabel{ln:agg}}
  }
}
\BlankLine
\nonl\phase{Phase 2 -- query expansion and report retrieval}\;
$\tilde{x}\gets f_\theta\bigl(\pexp(x,\cioc)\bigr)$ \Rem*[r]{hypothetical alert}\nllabel{ln:exp}
$\mathbf{q}\gets E(\tilde{x})$\;\nllabel{ln:emb}
$\crep\gets\topk_{u\in\KB}\ s(\mathbf{q},d_u)$ \Rem*[r]{\cref{eq:topk}}\nllabel{ln:topk}
\BlankLine
\nonl\phase{Phase 3 -- role-aligned generation}\;
$\rsoc\gets f_\theta\bigl(\psoc(x,\cioc)\bigr)$ \Rem*[r]{SOC stage}\nllabel{ln:soc}
$\rcti\gets f_\theta\bigl(\pcti(x,\rsoc,\crep)\bigr)$ \Rem*[r]{CTI stage}
$\rir\gets f_\theta\bigl(\pir(x,\rsoc,\rcti)\bigr)$ \Rem*[r]{IR stage}\nllabel{ln:ir}
\Return{$(\rsoc,\rcti,\rir)$}\;\nllabel{ln:ret}
\end{algorithm}

For $m$ observables, the system makes at most $m\,|\mathcal{A}|$ lookups, one query embedding call, one nearest-neighbor search and four LLM calls. One LLM call expands the query and three produce the role-specific outputs. At most $kL$ characters of report text enter the CTI prompt, excluding metadata. Once enrichment is complete, the SOC assessment can run concurrently with query expansion and report retrieval. Under this schedule, the critical path has duration
\begin{equation}\label{eq:latency}
T \;\approx\; T_{\mathrm{enr}} + \max\{\,T_{\mathrm{exp}}+T_{\mathrm{ret}},\ T_{\mathrm{soc}}\,\} + T_{\mathrm{cti}} + T_{\mathrm{ir}},
\end{equation}
where the terms denote the durations of enrichment, expansion, retrieval and the three stages. The present evaluation focuses on response quality and evidence grounding; end-to-end latency, throughput and analyst time-on-task are not measured and are not used as performance claims.

\Cref{fig:example} illustrates the full workflow using an emulated data exfiltration
scenario involving the transfer of an archived file to an
external IP address. The SOC stage assesses the severity of
the alert using indicator-level intelligence, while the CTI
stage correlates the observed behavior with retrieved threat
reports and identifies the corresponding MITRE ATT\&CK
technique (T1041). Based on these assessments, the IR stage
generates a response plan covering containment, eradication,
recovery, and prevention. The example also illustrates the
importance of human oversight, as potential threat actor
associations require further validation before attribution.

\section{Experimental evaluation and discussion}
\label{sec:evaluation}

This section describes the experimental setup and evaluation
methodology. We then report the results on production and emulated
alerts, examine the contribution of each intelligence source, and
compare role-aligned reasoning with direct generation. We conclude
by discussing the operational implications and limitations of the
findings.

\subsection{Experimental setup}
\label{sec:setup}

We selected two datasets to capture different aspects of incident
response. Production alerts reflect the uncertainty analysts face
during routine triage. Emulated alerts allow us to identify the
specific action that triggered each alert and to examine how the
generated response relates to that action.

We randomly sampled 100 alerts recorded by the LogPoint
SIEM~\cite{noauthor_logpoint_nodate} at
Oodrive~\cite{noauthor_OODRIVE_nodate} between August~10 and
September~8, 2024. We included alerts regardless of whether an
incident had been confirmed. As the alerts were not retrospectively
adjudicated, the proportion of benign events remains unknown.

\begin{figure}[t]
\centering
\includegraphics[width=\figone]{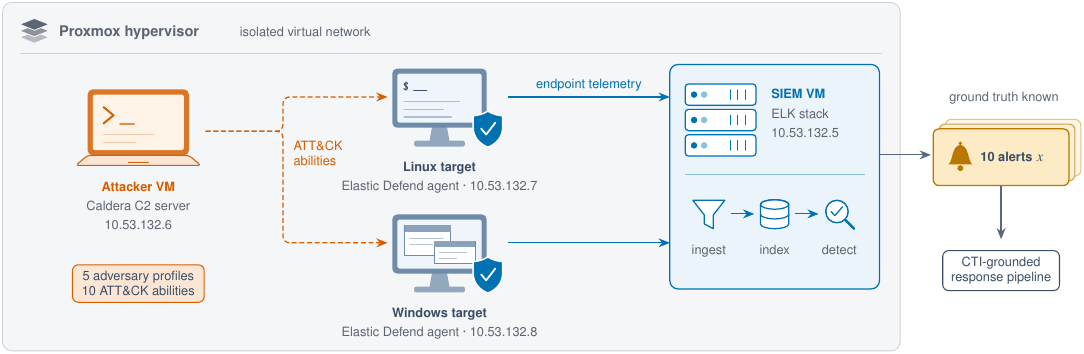}
\caption{Testbed used to emulate incidents with known ground truth. Endpoint agents forward telemetry from both targets to the SIEM.}
\label{fig:testbed}
\end{figure}

For the controlled evaluation, we deployed an isolated testbed
on Proxmox (\cref{fig:testbed}). A Linux virtual machine running
Caldera~\cite{noauthor_caldera_nodate} executed actions mapped
to MITRE ATT\&CK techniques~\cite{noauthor_mitre_nodate} against
Windows and Linux hosts. Elastic Defend agents~\cite{noauthor_elastic_nodate}
forwarded endpoint telemetry to a dedicated ELK
stack~\cite{noauthor_elk_nodate}, where detection rules generated
the alerts.

We executed ten Caldera abilities across five adversary profiles
(\cref{tab:sim-attacks}). Each ability generated one alert, which
we refer to as an \emph{emulated incident}. For example, the
Advanced Thief profile produced separate alerts for file
collection, compression, and exfiltration. The execution logs
establish the action behind each alert. They do not establish
a unique response plan or the identity of a real threat actor.

\begin{table*}[t]
\centering
\caption{Attacks executed in the controlled testbed to generate the emulated incidents.}
\label{tab:sim-attacks}
\footnotesize
\setlength{\tabcolsep}{5pt}
\renewcommand{\arraystretch}{1.12}
\begin{tabularx}{\textwidth}{@{}L{2.4cm}L{4.1cm}L{2.5cm}YC{1.3cm}@{}}
\toprule
\textbf{Adversary profile} & \textbf{Ability} & \textbf{Tactic} & \textbf{MITRE ATT\&CK technique} & \textbf{Host} \\
\midrule
\multirow{3}{*}{Advanced Thief}
& Advanced File Search and Stager & Collection & T1119 -- Automated Collection & Linux \\
& Compress staged directory & Collection & T1560.001 -- Archive Collected Data: Archive via Utility & Linux \\
& Exfil staged directory & Exfiltration & T1041 -- Exfiltration Over C2 Channel & Linux \\
\midrule
\multirow{2}{*}{Stowaway}
& Discover injectable process & Discovery & T1057 -- Process Discovery & Windows \\
& Inject Sandcat into process & Defense Evasion & T1055.002 -- Process Injection: Portable Executable Injection & Windows \\
\midrule
\multirow{2}{*}{Atomic}
& NMAP scan & Reconnaissance & T1595 -- Active Scanning$^{\dagger}$ & Linux \\
& Access \texttt{/etc/shadow} (local) & Credential Access & T1003.008 -- OS Credential Dumping: \texttt{/etc/passwd} and \texttt{/etc/shadow} & Linux \\
\midrule
Windows Worm \#1
& Collect ARP details & Discovery & T1018 -- Remote System Discovery & Windows \\
\midrule
\multirow{2}{*}{Super Spy}
& Find files & Collection & T1005 -- Data from Local System & Windows \\
& Exfil staged directory (Windows) & Exfiltration & T1041 -- Exfiltration Over C2 Channel & Windows \\
\bottomrule
\multicolumn{5}{@{}l}{\rule{0pt}{2.6ex}$^{\dagger}$\,The legacy PRE-ATT\&CK identifier of this technique is T1254 (Conduct Active Scanning).}
\end{tabularx}
\end{table*}

\Cref{tab:config} summarizes the implementation. We queried
VirusTotal~\cite{noauthor_virusTotal_nodate} for the observables
extracted from each alert and used the results to expand the
search query. We constructed the report index from the VX
Underground APT collection~\cite{noauthor_vx_nodate}. We extracted
the text with PyMuPDF~\cite{noauthor_pymupdf_nodate}, split it
into passages of up to 1{,}000 characters, and stored their
embeddings in Chroma. Each query returned the seven most similar
passages.

\begin{table}[t]
\centering
\caption{Configuration used in all experiments.}
\label{tab:config}
\footnotesize
\renewcommand{\arraystretch}{1.12}
\begin{tabularx}{\columnwidth}{@{}L{2.75cm}Y@{}}
\toprule
\textbf{Component} & \textbf{Setting} \\
\midrule
Generator $f_\theta$ & GPT-4.1 \\
Encoder $E$ & \texttt{text-embedding-ada-002}, $p=1536$ \\
Indicator channel $\mathcal{A}$ & VirusTotal API (IP addresses, domains, URLs, file hashes) \\
Report corpus $\mathcal{C}$ & VX Underground APT collection \\
Text extraction & PyMuPDF \\
Chunking $\chi_L$ & Recursive character splitter, $L=1000$ characters \\
Vector store & Chroma \\
Retrieval depth & $k=7$ \\
LLM judges $\mathcal{J}$ & Mistral-large-2407, Qwen2.5-72B-Instruct, Llama-3.3-70B-Instruct \\
Production SIEM & LogPoint \\
Testbed & Proxmox, Caldera, Elastic Defend, ELK stack \\
\bottomrule
\end{tabularx}
\end{table}

We compared two generation strategies using the same model,
alert, and retrieved material. In the \emph{direct} configuration,
a single prompt receives the alert, indicator records, and report
passages (\cref{eq:direct}). In the \emph{role-aligned}
configuration, the model first produces the SOC assessment and
then the CTI analysis. The final call receives the alert and both
assessments to draft the response plan (\cref{eq:soc,eq:cti,eq:ir}).

\begin{figure*}[!t]
\centering
\includegraphics[width=\figtwo]{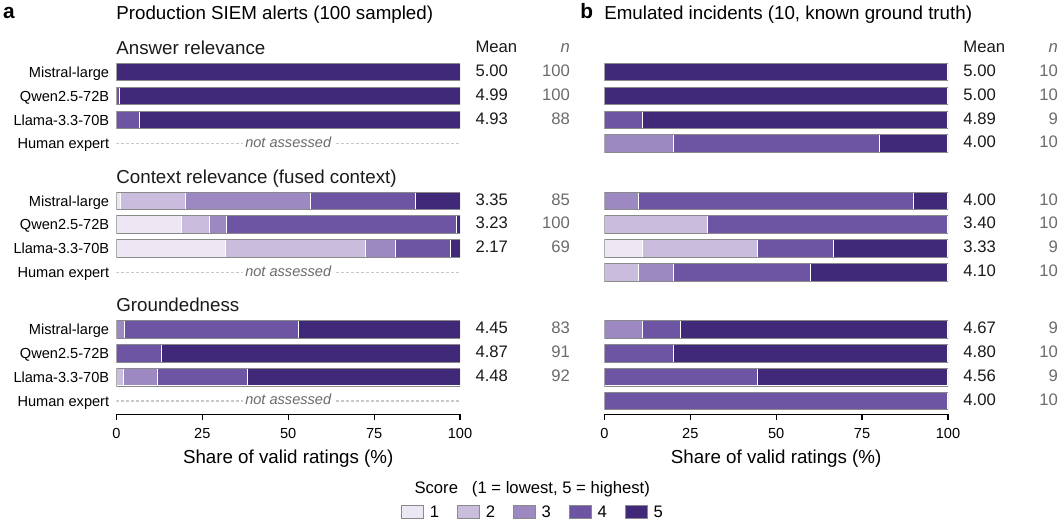}
\caption{Distribution of scores per rater on (a) the 100 production alerts and (b) the 10 emulated incidents. Each bar shows the share of available ratings at each score; \emph{Mean} is the mean score and $n$ the number of available ratings. Context relevance refers to the fused context. The human expert rated the emulated incidents only.}
\label{fig:distributions}
\end{figure*}

\begin{table*}[!t]
\centering
\caption{Mean scores (1--5 scale) with 95\% bootstrap confidence intervals and number of available ratings $n$. Context relevance is reported for the fused context and for each channel separately. The mean of judges is the unweighted mean of the three judge means.}
\label{tab:summary}
\footnotesize
\setlength{\tabcolsep}{5.5pt}
\renewcommand{\arraystretch}{1.08}
\begin{adjustbox}{max width=\textwidth}
\begin{tabular}{@{}llrccrcc@{}}
\toprule
& & \multicolumn{3}{c}{\textbf{Production alerts}} & \multicolumn{3}{c}{\textbf{Emulated incidents}} \\
\cmidrule(lr){3-5}\cmidrule(l){6-8}
\textbf{Rater} & \textbf{Criterion} & $n$ & \textbf{Mean} & \textbf{95\% CI} & $n$ & \textbf{Mean} & \textbf{95\% CI} \\
\midrule
\multirow{5}{*}{Mistral-large-2407} & Answer relevance & 100 & 5.00 & [5.00, 5.00] & 10 & 5.00 & [5.00, 5.00] \\
 & Context relevance, fused & 85 & 3.35 & [3.14, 3.56] & 10 & 4.00 & [3.70, 4.30] \\
 & Context relevance, indicators only & 92 & 2.62 & [2.33, 2.90] & 10 & 3.10 & [2.20, 4.00] \\
 & Context relevance, reports only & 83 & 2.69 & [2.48, 2.90] & 8 & 3.50 & [2.62, 4.38] \\
 & Groundedness & 83 & 4.45 & [4.33, 4.57] & 9 & 4.67 & [4.22, 5.00] \\
\midrule
\multirow{5}{*}{Qwen2.5-72B-Instruct} & Answer relevance & 100 & 4.99 & [4.97, 5.00] & 10 & 5.00 & [5.00, 5.00] \\
 & Context relevance, fused & 100 & 3.23 & [2.99, 3.46] & 10 & 3.40 & [2.80, 4.00] \\
 & Context relevance, indicators only & 100 & 2.41 & [2.18, 2.63] & 10 & 2.70 & [1.80, 3.60] \\
 & Context relevance, reports only & 100 & 1.95 & [1.85, 2.05] & 10 & 2.80 & [2.30, 3.40] \\
 & Groundedness & 91 & 4.87 & [4.79, 4.93] & 10 & 4.80 & [4.50, 5.00] \\
\midrule
\multirow{5}{*}{Llama-3.3-70B-Instruct} & Answer relevance & 88 & 4.93 & [4.88, 4.98] & 9 & 4.89 & [4.67, 5.00] \\
 & Context relevance, fused & 69 & 2.17 & [1.91, 2.45] & 9 & 3.33 & [2.33, 4.33] \\
 & Context relevance, indicators only & 88 & 1.94 & [1.84, 2.05] & 10 & 2.50 & [1.60, 3.50] \\
 & Context relevance, reports only & 100 & 2.36 & [2.26, 2.46] & 10 & 3.20 & [2.60, 3.80] \\
 & Groundedness & 92 & 4.48 & [4.32, 4.63] & 9 & 4.56 & [4.22, 4.89] \\
\midrule
\multirow{5}{*}{Mean of judges} & Answer relevance &  & 4.97 &  &  & 4.96 &  \\
 & Context relevance, fused &  & 2.92 &  &  & 3.58 &  \\
 & Context relevance, indicators only &  & 2.32 &  &  & 2.77 &  \\
 & Context relevance, reports only &  & 2.33 &  &  & 3.17 &  \\
 & Groundedness &  & 4.60 &  &  & 4.67 &  \\
\midrule
\multirow{3}{*}{Human expert} & Answer relevance & -- & -- & -- & 10 & 4.00 & [3.60, 4.40] \\
 & Context relevance, fused & -- & -- & -- & 10 & 4.10 & [3.50, 4.60] \\
 & Groundedness & -- & -- & -- & 10 & 4.00 & [4.00, 4.00] \\
\bottomrule
\end{tabular}
\end{adjustbox}
\end{table*}

\subsection{Evaluation methodology}
\label{sec:methodology}

We evaluated three properties commonly used to assess RAG
systems~\cite{es2024ragas}. \emph{Answer relevance} (AR) measures
how directly the response addresses the alert. \emph{Context
relevance} (CR) measures how closely the retrieved material
relates to the alert. \emph{Groundedness} (GR) measures the extent
to which that material supports the generated response.

We used three LLM judges (\cref{tab:config}) from model families
distinct from the generator to reduce the risk of
self-preference~\cite{gu2024llmjudgesurvey}. Each judge evaluated
the outputs separately using criterion-specific
prompts~\cite{zheng2023judge} and
returned a score from 1 to 5 with a brief rationale. Higher
scores indicate better performance.

For alert $x_i$, let $\hat{r}_i$ denote the response under
evaluation and let $c_{\mathrm{ioc},i}$ and $c_{\mathrm{rep},i}$
denote the indicator records and report passages, respectively.
The scoring functions for judge $j\in\mathcal{J}$ are
\begin{equation}\label{eq:metrics}
\begin{aligned}
s^{\mathrm{AR}}_{j,i} &= J^{\mathrm{AR}}_{j}\bigl(x_i,\ \hat{r}_i\bigr),\\
s^{\mathrm{CR}}_{j,i}(c) &= J^{\mathrm{CR}}_{j}\bigl(x_i,\ c\bigr),\\
s^{\mathrm{GR}}_{j,i} &= J^{\mathrm{GR}}_{j}\bigl(\hat{r}_i,\ c_{\mathrm{ioc},i}\cup c_{\mathrm{rep},i}\bigr),
\end{aligned}
\end{equation}
where $c$ denotes the context presented to the judge. We assessed
context relevance separately for indicator records, report
passages, and their union. The report passages were retrieved
using the same expanded query in all cases. This comparison
varies the evidence shown to the judge without regenerating the
response.

One cybersecurity analyst rated the role-aligned outputs for
the ten emulated incidents using the same three criteria. The
analyst also compared the two responses to each alert, selected
the preferred response, and explained the choice. The automated
comparison of generation strategies used production alerts.

The number of available ratings varied across judges and
criteria. We reconstructed the frequency of each score from
the reported percentages and inferred sample sizes in \ref{app:distributions}. For judge $j$ and
criterion $m$, let $n^{m}_{j,v}$ denote the count for score
$v\in\{1,\ldots,5\}$ and $n^{m}_j=\sum_{v=1}^{5}n^{m}_{j,v}$.
We computed the mean for each judge and then averaged the three
means with equal weights,
\begin{equation}\label{eq:aggregate}
\bar{s}^{\,m}_j =
\frac{\sum_{v=1}^{5}v\,n^{m}_{j,v}}{n^{m}_j},
\qquad
\bar{s}^{\,m} =
\frac{1}{|\mathcal{J}|}\sum_{j\in\mathcal{J}}\bar{s}^{\,m}_j.
\end{equation}

For each rater and criterion in \cref{tab:summary}, we estimated
a 95\% percentile bootstrap confidence interval using $10^4$
resamples from the reconstructed distribution. Counting the
three context variants separately gives five ratings per alert
and judge. The reconstructed counts account for 1{,}371 of
1{,}500 possible model ratings on production alerts (91.4\%)
and 144 of 150 on emulated incidents (96.0\%). We report the
expert scores separately.

\begin{figure}[!t]
\centering
\includegraphics[width=\figone]{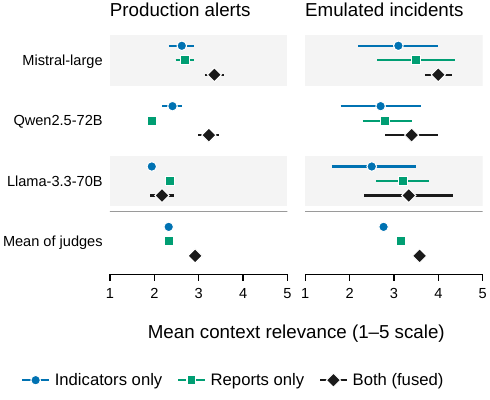}
\caption{Context relevance of each retrieval channel and of their fusion. Markers show mean scores and whiskers 95\% bootstrap confidence intervals; the bottom row is the unweighted mean of the three judges.}
\label{fig:complementarity}
\end{figure}

\begin{figure}[!t]
\centering
\includegraphics[width=\figone]{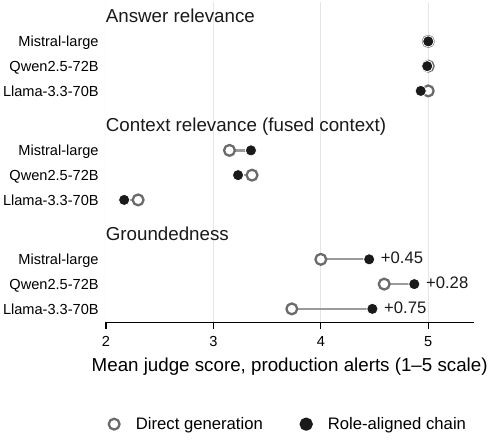}
\caption{Mean ratings for staged and direct generation on production alerts. Labels show differences in groundedness. Both configurations use the same retrieved material.}
\label{fig:ablation}
\end{figure}

\begin{table}[!t]
\centering
\caption{Mean scores of direct generation (D) and of the role-aligned chain (C) on the production alerts, per judge and averaged over judges. Retrieval is identical in both configurations.}
\label{tab:ablation}
\footnotesize
\setlength{\tabcolsep}{3.9pt}
\renewcommand{\arraystretch}{1.08}
\begin{adjustbox}{max width=\columnwidth}
\begin{tabular}{@{}lcccccccc@{}}
\toprule
& \multicolumn{2}{c}{\textbf{Mistral}} & \multicolumn{2}{c}{\textbf{Qwen}} & \multicolumn{2}{c}{\textbf{Llama}} & \multicolumn{2}{c}{\textbf{Mean}} \\
\cmidrule(lr){2-3}\cmidrule(lr){4-5}\cmidrule(lr){6-7}\cmidrule(l){8-9}
\textbf{Criterion} & D & C & D & C & D & C & D & C \\
\midrule
Answer relevance & 5.00 & 5.00 & 5.00 & 4.99 & 5.00 & 4.93 & 5.00 & 4.97 \\
Context rel., fused & 3.15 & 3.35 & 3.36 & 3.23 & 2.30 & 2.17 & 2.94 & 2.92 \\
Context rel., indicators & 2.62 & 2.62 & 2.47 & 2.41 & 1.77 & 1.94 & 2.29 & 2.32 \\
Context rel., reports & 2.47 & 2.69 & 1.96 & 1.95 & 2.36 & 2.36 & 2.26 & 2.33 \\
\midrule
Groundedness & 4.00 & 4.45 & 4.59 & 4.87 & 3.73 & 4.48 & 4.11 & 4.60 \\
\quad gain $\Delta$ & \multicolumn{2}{c}{$+$0.45} & \multicolumn{2}{c}{$+$0.28} & \multicolumn{2}{c}{$+$0.75} & \multicolumn{2}{c}{$+$0.49} \\
\bottomrule
\end{tabular}
\end{adjustbox}
\end{table}

\begin{table*}[!t]
\centering
\caption{Expert comparison of the role-aligned chain and direct generation on the emulated incidents. The rationales are summarized.}
\label{tab:expert_comp}
\footnotesize
\setlength{\tabcolsep}{5pt}
\renewcommand{\arraystretch}{1.14}
\begin{tabularx}{\textwidth}{@{}L{2.4cm}C{1.1cm}C{1.4cm}Y@{}}
\toprule
\textbf{Adversary profile} & \textbf{Alerts} & \textbf{Preferred} & \textbf{Expert rationale} \\
\midrule
Advanced Thief & 0--2 & Chain & The analysis links file collection and compression to data theft. \\
\midrule
Stowaway & 3--4 & Chain & The analysis relates process discovery to subsequent injection. \\
\midrule
Atomic & 5--6 & Chain & The analysis explains how the observed techniques may relate to the suspected objective. \\
\midrule
Windows Worm \#1 & 7 & Chain & The analysis explains how host discovery could support propagation. \\
\midrule
Super Spy & 8--9 & Chain & The analysis connects collection and exfiltration to a possible espionage objective. \\
\bottomrule
\end{tabularx}
\end{table*}

\subsection{Experimental results}
\label{sec:results}

\Cref{fig:distributions} shows how the ratings vary across
judges and datasets. \Cref{tab:summary} reports the means,
confidence intervals, and number of ratings for each comparison.

\paragraph{Production and emulated alerts}
On production alerts, the three judges assigned a mean score of
4.97 to answer relevance and 4.60 to groundedness. Between 93.2\%
and 100\% of the available answer relevance ratings were 5.
This ceiling effect leaves little room to distinguish responses
that address the alert but differ in technical quality.

The judges differed most in their assessment of the combined
context. Mistral, Qwen, and Llama assigned mean relevance scores
of 3.35, 3.23, and 2.17, respectively. Llama rated 50 of 69
contexts at 2 or below, compared with 17 of 85 for Mistral and
27 of 100 for Qwen. The sets of rated alerts may differ across
judges.

On emulated incidents, mean answer relevance and groundedness
were 4.96 and 4.67, respectively. Mean context relevance was
higher than on production alerts (3.58 versus 2.92). The expert
assigned lower scores than the automated judges to answer
relevance (4.00) and groundedness (4.00), but a higher score to
context relevance (4.10). The expert assigned the same
groundedness score of 4 to all ten responses.

\paragraph{Complementarity of threat intelligence sources}
On production alerts, the combined context received a mean
relevance score of 2.92, compared with 2.32 for indicator records
and 2.33 for report passages. On emulated incidents, the
corresponding scores were 3.58, 2.77, and 3.17
(\cref{fig:complementarity}).

The combined context ranked first in five of the six comparisons
across judges and datasets. The exception was Llama on production
alerts, where report passages alone scored 2.36 ($n=100$) and
the combined context scored 2.17 ($n=69$). The unequal counts
limit direct comparison of these means.

\paragraph{Ablation study of role-aligned reasoning}
All three judges assigned higher mean groundedness scores to
role-aligned generation on production alerts
(\cref{fig:ablation,tab:ablation}). The difference was 0.45
points for Mistral, 0.28 for Qwen, and 0.75 for Llama. Across
judges, mean groundedness increased from 4.11 to 4.60. Answer
relevance remained near the upper end of the scale for both
direct and role-aligned generation (5.00 and 4.97, respectively).

Although both configurations used the same retrieved material,
the differences in mean context relevance ranged from $-0.13$
to $+0.22$ points across judges and context variants. Repeated
scoring and differences in rating availability could both
contribute to this variation. Only aggregate means were available
for direct generation, precluding a paired analysis.

The expert preferred the role-aligned response in all ten
emulated cases. As summarized in \cref{tab:expert_comp}, the
expert valued explanations that connected an observed action
to a plausible objective. In the Advanced Thief scenario, for
example, the staged analysis explained how file collection and
compression could support subsequent data theft.

\subsection{Discussion}
\label{sec:discussion}

The production results illustrate why evidence relevance and
response groundedness warrant separate evaluation. A model may
accurately summarize a retrieved report even when the report
offers little insight into the alert. The aggregate scores
cannot establish how often high groundedness and low context
relevance occurred together on individual alerts. An alert-level
review could distinguish gaps in source coverage from failures
to retrieve relevant passages already present in the index.

The exfiltration example in \cref{fig:example} illustrates the
consequences for attribution. The alert records a file transfer,
and several vendors flag the destination. The CTI analysis
suggests similarities to APT28 and APT37, while one of the
displayed reports concerns APT35. The excerpts shown do not
establish either proposed association. An analyst can therefore
investigate the transfer while withholding judgment about the
actor responsible.

The higher groundedness ratings and the expert's preference
suggest that intermediate assessments may help organize the
evidence around an incident. They also give reviewers a way
to identify where an unsupported interpretation entered the
analysis. However, the final stage has no direct access to the
retrieved records. An omission or error in either assessment
may persist in the response plan. The comparison also changes
the number of model calls, the instructions, and the availability
of intermediate outputs together. The observed difference of
0.49 points therefore applies to the complete generation
strategies.

\paragraph{Operational and security implications}
Responders need access to the original alert, the retrieved
sources, and the intermediate assessments before approving
potentially disruptive actions~\cite{barnes2026opensec}. External
intelligence can contain misleading claims or malicious
instructions~\cite{meng2025ctivuln,ferrag2025protocolexploits}.
A deployment should preserve source provenance, restrict access
to the report index, protect alert data sent to external services,
and validate intermediate outputs before passing them to the
next stage~\cite{patel2026agentra}.

\paragraph{Limitations and threats to validity}

The evaluation combines production alerts from a single
organization with controlled attack scenarios, which may limit
the generalizability of the findings. Using three LLM judges and expert review
of the emulated cases cannot rule out shared evaluation biases. The bootstrap intervals are conditional
on the inferred counts and do not account for dependence within
adversary profiles. We held the underlying models and retrieval
parameters fixed to compare generation strategies. Assessing
operational outcomes requires a separate deployment study.

\section{Conclusion and future research}\label{sec:conclusion}

The proposed framework uses indicator records and threat reports to draft a triage assessment, a CTI analysis and a response plan. Separating these outputs makes the information passed between stages available for review.

With retrieval held fixed, all three judges gave staged responses higher mean groundedness scores on production alerts. The average difference was 0.49 points on a five-point scale. The analyst also preferred the staged responses in all ten emulated cases. A separate comparison favored combining both sources in five of six settings, although the relevance of the combined material remained modest on production alerts.

Future research should examine whether responses that are better supported by evidence lead to better operational decisions. A prospective study could restrict retrieval to evidence available at alert time, compare prompts under matched token budgets and ask multiple analysts to evaluate recommended actions on adjudicated benign and malicious alerts. Measuring unnecessary containment and time to a correct decision would connect response quality to operational outcomes.

\section*{Data availability}
The source code and supporting research materials are available
from the corresponding author upon reasonable request. These
materials include the prompt templates, experimental configurations,
emulated alerts, model outputs for the emulated cases, and aggregate
evaluation data. Confidentiality restrictions prevent the release
of production alerts and their associated outputs.

\appendix

\section{Prompt templates}\label{app:prompts}
\setcounter{table}{0}\setcounter{figure}{0}

The three role prompts used in Phase~3 are reproduced below. Placeholders in braces are filled at run time with the alert, the retrieved contexts and the upstream artifacts.

\begin{promptbox}{SOC prompt $\psoc$}
You are a SOC (Security Operations Center) Analyst. Your task is to perform an initial triage and enrichment of the SIEM alert based on the provided context.

1- Analyze the SIEM alert and correlate it with the VirusTotal results provided.\\
2- If a match is found in VirusTotal, explain the alert:\\
\hspace*{1em}- Describe the potential threat, method of operation, and possible implications.\\
\hspace*{1em}- Reference the matched VirusTotal entry clearly.\\
3- Assign a preliminary severity rating based on the VirusTotal findings and any observable patterns.

Only use the VirusTotal results and the SIEM alert content. Do not use external intelligence documents. If no relevant matches are found, state it clearly.

Incident (SIEM LOG): \slot{question}

VirusTotal Results: \slot{virustotal\_context}

Output:::
\end{promptbox}

\begin{promptbox}{CTI prompt $\pcti$}
You are a CTI (Cyber Threat Intelligence) Analyst. Your task is to enhance the SOC Analyst's findings by correlating them with Cyber Threat Intelligence (CTI) context.

1- Review the indicators and preliminary findings provided by the SOC Analyst.\\
2- Analyze the retrieved CTI documents.\\
3- Summarize any relevant threat actor associations, malware families, TTPs (Tactics, Techniques, and Procedures), or campaigns:\\
\hspace*{1em}- Include the full name or title of any matched CTI document.

Focus only on CTI documents and SOC findings. If no CTI match is found, state it explicitly.

Incident (SIEM LOG): \slot{question}

SOC Analyst findings: \slot{soc\_findings}

CTI Documents: \slot{cti\_context}

Output:::
\end{promptbox}

\begin{promptbox}{IR prompt $\pir$}
You are an Incident Responder (IR). Based on the provided analysis, your task is to create a detailed and actionable incident response plan.

Approach the task thoroughly---step-by-step reasoning before and after each recommended action is encouraged. Be as comprehensive as needed.

1. **Review the Findings**\\
\hspace*{1em}- Carefully review the information from the SOC and CTI analysts.

2. **Summarize the Incident**\\
\hspace*{1em}- Clearly describe the nature of the incident.\\
\hspace*{1em}- Reference any VirusTotal entries or CTI documents by their full names.\\
\hspace*{1em}- Outline the suspected threat actor's objectives, methods of operation TTPs (Tactics, Techniques, and Procedures), and potential impact.

3. **Develop an Incident Response Strategy**\\
\hspace*{1em}- **Containment**: Immediate steps to limit the spread or impact.\\
\hspace*{1em}- **Eradication/Remediation**: Actions to eliminate the threat and repair affected systems.\\
\hspace*{1em}- **Recovery**: Guidance to safely restore operations.\\
\hspace*{1em}- **Prevention**: Recommendations to prevent similar incidents in the future.

**Important Notes:**\\
- Use only the information provided in the SOC and CTI findings.\\
- Do not perform any additional research.\\
- If conclusions cannot be drawn from the given data, state this explicitly.

Incident (SIEM LOG): \slot{question}

SOC Analyst findings: \slot{soc\_findings}

CTI Analyst findings: \slot{cti\_findings}

Output::
\end{promptbox}

\section{Score distributions for role-aligned generation}\label{app:distributions}
\renewcommand{\thetable}{B.\arabic{table}}\renewcommand{\theHtable}{B.\arabic{table}}\setcounter{table}{0}

\Cref{tab:distributions} reports the distribution of scores by rater and criterion. The inferred counts $n$ underlie \cref{fig:distributions,tab:summary}.

\begin{table}[!ht]
\centering
\caption{Share of available ratings (\%) at each score (1--5) and inferred number of ratings $n$, per rater and criterion.}
\label{tab:distributions}
\footnotesize
\setlength{\tabcolsep}{4.2pt}
\renewcommand{\arraystretch}{1.04}
\begin{adjustbox}{max width=\columnwidth}
\begin{tabular}{@{}lrrrrrr@{}}
\toprule
\textbf{Rater / criterion} & $n$ & \textbf{1} & \textbf{2} & \textbf{3} & \textbf{4} & \textbf{5} \\
\midrule
\multicolumn{7}{@{}l}{\textbf{Production alerts}} \\[1pt]
\multicolumn{7}{@{}l}{\textit{Mistral-large-2407}} \\
\quad Answer relevance & 100 & 0.0 & 0.0 & 0.0 & 0.0 & 100.0 \\
\quad Context rel., fused & 85 & 1.2 & 18.8 & 36.5 & 30.6 & 12.9 \\
\quad Context rel., indicators only & 92 & 38.0 & 2.2 & 28.3 & 22.8 & 8.7 \\
\quad Context rel., reports only & 83 & 0.0 & 59.0 & 24.1 & 6.0 & 10.8 \\
\quad Groundedness & 83 & 0.0 & 0.0 & 2.4 & 50.6 & 47.0 \\
\multicolumn{7}{@{}l}{\textit{Qwen2.5-72B-Instruct}} \\
\quad Answer relevance & 100 & 0.0 & 0.0 & 0.0 & 1.0 & 99.0 \\
\quad Context rel., fused & 100 & 19.0 & 8.0 & 5.0 & 67.0 & 1.0 \\
\quad Context rel., indicators only & 100 & 37.0 & 0.0 & 50.0 & 11.0 & 2.0 \\
\quad Context rel., reports only & 100 & 16.0 & 73.0 & 11.0 & 0.0 & 0.0 \\
\quad Groundedness & 91 & 0.0 & 0.0 & 0.0 & 13.2 & 86.8 \\
\multicolumn{7}{@{}l}{\textit{Llama-3.3-70B-Instruct}} \\
\quad Answer relevance & 88 & 0.0 & 0.0 & 0.0 & 6.8 & 93.2 \\
\quad Context rel., fused & 69 & 31.9 & 40.6 & 8.7 & 15.9 & 2.9 \\
\quad Context rel., indicators only & 88 & 14.8 & 76.1 & 9.1 & 0.0 & 0.0 \\
\quad Context rel., reports only & 100 & 0.0 & 66.0 & 32.0 & 2.0 & 0.0 \\
\quad Groundedness & 92 & 0.0 & 2.2 & 9.8 & 26.1 & 62.0 \\
\midrule
\multicolumn{7}{@{}l}{\textbf{Emulated incidents}} \\[1pt]
\multicolumn{7}{@{}l}{\textit{Mistral-large-2407}} \\
\quad Answer relevance & 10 & 0.0 & 0.0 & 0.0 & 0.0 & 100.0 \\
\quad Context rel., fused & 10 & 0.0 & 0.0 & 10.0 & 80.0 & 10.0 \\
\quad Context rel., indicators only & 10 & 20.0 & 20.0 & 20.0 & 10.0 & 30.0 \\
\quad Context rel., reports only & 8 & 0.0 & 25.0 & 37.5 & 0.0 & 37.5 \\
\quad Groundedness & 9 & 0.0 & 0.0 & 11.1 & 11.1 & 77.8 \\
\multicolumn{7}{@{}l}{\textit{Qwen2.5-72B-Instruct}} \\
\quad Answer relevance & 10 & 0.0 & 0.0 & 0.0 & 0.0 & 100.0 \\
\quad Context rel., fused & 10 & 0.0 & 30.0 & 0.0 & 70.0 & 0.0 \\
\quad Context rel., indicators only & 10 & 30.0 & 20.0 & 10.0 & 30.0 & 10.0 \\
\quad Context rel., reports only & 10 & 0.0 & 40.0 & 50.0 & 0.0 & 10.0 \\
\quad Groundedness & 10 & 0.0 & 0.0 & 0.0 & 20.0 & 80.0 \\
\multicolumn{7}{@{}l}{\textit{Llama-3.3-70B-Instruct}} \\
\quad Answer relevance & 9 & 0.0 & 0.0 & 0.0 & 11.1 & 88.9 \\
\quad Context rel., fused & 9 & 11.1 & 33.3 & 0.0 & 22.2 & 33.3 \\
\quad Context rel., indicators only & 10 & 30.0 & 40.0 & 0.0 & 10.0 & 20.0 \\
\quad Context rel., reports only & 10 & 0.0 & 20.0 & 60.0 & 0.0 & 20.0 \\
\quad Groundedness & 9 & 0.0 & 0.0 & 0.0 & 44.4 & 55.6 \\
\multicolumn{7}{@{}l}{\textit{Human expert}} \\
\quad Answer relevance & 10 & 0.0 & 0.0 & 20.0 & 60.0 & 20.0 \\
\quad Context rel., fused & 10 & 0.0 & 10.0 & 10.0 & 40.0 & 40.0 \\
\quad Groundedness & 10 & 0.0 & 0.0 & 0.0 & 100.0 & 0.0 \\
\bottomrule
\end{tabular}
\end{adjustbox}
\end{table}

\bibliographystyle{elsarticle-num}
\bibliography{Bibliography}

\end{document}